\documentclass{JFM-FLM_Au}

\lefttitle{Igbinoba 2027}
\righttitle{Energy-containing boundary-layer turbulence}

\title{Energy-Containing Boundary-Layer Turbulence Across the Sea--Land Transition in Landfalling Hurricanes. Part I: Characteristics and Spatial Organization}

\author{Michael Igbinoba\aff{1}}

\affiliation{\aff{1}Department of Computer Science, Princeton University, Princeton, USA}

\corresau{Michael Igbinoba, mi0894@princeton.edu}
\DeclareCaptionFont{customsize}{\fontsize{7}{8.5}\selectfont}

\AtBeginDocument{%
    \captionsetup{font=customsize}
}

\makeatletter
\@ifpackageloaded{hyperref}{}{\usepackage[hidelinks]{hyperref}}
\makeatother

\makeatletter
\renewcommand{\oddabsfooterflag}{\hfill\thepage}
\renewcommand{\evenabsfooterflag}{\thepage\hfill}
\makeatother

\begin{document}
\maketitle

\begin{abstract}
\noindent\textbf{Abstract.}
The adjustment of energy-containing boundary-layer turbulence
across the sea--land transition is investigated using 27
large-eddy simulations spanning three background-flow intensity
regimes, terrestrial surface roughness lengths and sea surface
temperatures. Spectral analysis, quadrant analysis and
three-dimensional spatial statistics are employed to characterize
the evolution of turbulent scales, geometrical anisotropy and
vertical momentum transport. Following the coastal transition,
the development of an internal boundary layer is accompanied
by a reduction in characteristic spanwise energy-containing
wavelengths, enhanced cross-shore elongation and reduced vertical
coherence. Near-surface horizontal aspect ratios increase from
approximately 3--4 offshore to 7--8 over land, with similar
structural adjustments observed across all intensity regimes.
The dominant momentum-transporting wavelengths broadly coincide
with the energy-containing wavelengths. Although the fractional
contribution of the selected energy-containing motions to
momentum transport decreases inland, their dimensional
contribution increases substantially. Quadrant analysis reveals
that these motions contribute appreciably to cumulative momentum
transport while retaining relatively few extreme transport events.
Three-dimensional conditional composites further demonstrate
the amplification and geometrical reorganization of organized
ejections and sweeps following the coastal transition. These
findings establish the sensitivity of energy-containing
turbulence to internal boundary layer development under intense
background-flow conditions. Enhanced mechanical production
associated with vertical shear is proposed as a potential
mechanism governing these adjustments, the dynamics of which
are examined in Part II of this study.
\end{abstract}

\section{Introduction}
\label{sec:headings}

\subsection{Impact of Hurricanes on Coastal Interests}

Hurricanes rank among the most economically destructive natural
hazards in the United States, with tropical cyclones responsible
for over \$1.5 trillion in inflation-adjusted losses from
billion-dollar disasters between 1980 and 2024, averaging
approximately \$23 billion per event \citep{NOAA2025}.
Their impacts extend beyond immediate structural damage,
producing long-term economic disruption, population displacement
and adverse public health outcomes in affected communities
\citep{Deryugina2018,YoungHsiang2024}. Historical assessments
of hurricane-related losses highlight the considerable exposure
of coastal populations and infrastructure to these events
\citep{Weinkle2018}, while changes in the destructive potential
of tropical cyclones raise concerns regarding future economic
losses \citep{Emanuel2005}. Wind-related structural damage is
particularly sensitive to the magnitude, duration and
directional variability of hurricane-force winds
\citep{MurnaneElsner2012,Done2018}. Following landfall,
increased surface drag contributes to the decay of the
hurricane wind field \citep{KaplanDeMaria1995,ChenRozoff2025}.
The subsequent adjustment of near-surface winds and turbulence
can produce substantial spatial variations in wind loading
over relatively short inland distances. Understanding the
characteristics of hurricane boundary-layer turbulence across
the coastal transition is therefore important for assessing
wind hazards and improving the resilience of coastal
infrastructure.

\subsection{Hurricane Boundary Layer Turbulence and
Interaction with Changing Surface Roughness}

The structure of wall-bounded turbulence is strongly influenced
by mean shear, surface roughness and stratification. Elongated
near-surface streaks and their associated ejections and sweeps
contribute substantially to vertical momentum transport
\citep{Townsend1976,Foster2006,Finnigan2009,GreeneSalesky2024}.
Hurricane boundary layers introduce additional dynamical
constraints through the rotation and curvature of the parent
vortex. These effects influence the mean boundary-layer wind
structure and low-level jet
\citep{Kepert2001,KepertWang2001,Chen2021}, and modify the
organization and spectral distribution of turbulent motions.
In particular, \citet{Momen2021} demonstrated that centrifugal
effects disrupt and reorient conventional elongated turbulent
streaks, redistributing energy towards smaller scales. Aircraft
observations also reveal intensity-dependent changes in the
spectral organization of tropical cyclone turbulence
\citep{Galperin2025}, while turbulence-resolving simulations
demonstrate the importance of momentum diffusion in modifying
the eyewall mean flow \citep{Oguejiofor2024}.

Strong velocity and vorticity gradients within hurricane
boundary layers support a range of organized motions.
Horizontal roll vortices arise through shear-driven
instabilities and contribute to nonlocal momentum transport
\citep{Foster2005,WangTang2024}. Conditional analyses of
near-surface turbulent eddies further reveal organized
structures associated with intense ejections and sweeps
\citep{OguejioforRichter2025}. At larger scales, wave-like
coherent structures along the inner edge of the eyewall
have been investigated through observations and numerical
simulations \citep{Yunge2024,FangChen2026,YungeNolan2026}.
These studies illustrate the diversity of organized motions
in hurricane flows and their potential importance for
near-surface winds, although their characteristic scales
and dynamical origins differ.

Observations of landfalling hurricanes document the formation
and downstream development of an internal boundary layer
(IBL) in response to abrupt changes in surface roughness
\citep{Hirth2012,Alford2020}. The IBL represents a spatially
developing, non-equilibrium response in which turbulence
retains characteristics of its upstream state while adjusting
to the new surface conditions \citep{Peterson1969}.
Large-eddy simulations reveal enhanced near-surface shear
and turbulent kinetic energy over land, together with the
development of a new logarithmic layer beneath the upstream
marine boundary layer \citep{ChenRozoff2025}. Studies resolving
urban roughness elements further demonstrate the sensitivity
of hurricane turbulence to surface geometry and vortex
rotation \citep{Rozoff2023,SabetSarvestaniMomen2026}.

The scale-dependent characteristics of turbulence undergoing
the sea--land transition remain incompletely understood,
particularly under intense background-flow conditions. The
energy-containing range is of particular interest because
it accounts for a substantial fraction of turbulent energy
and momentum transport, mediates interactions with the mean
flow, and supplies energy to smaller scales through nonlinear
interscale transfer. This two-part study investigates the
characteristics and dynamics of energy-containing boundary-layer
turbulence across the coastal transition.

Part I addresses the following question: How do the characteristic
scales, spatial organization, geometrical anisotropy and
momentum-transporting properties of energy-containing turbulence
evolve across a coastal transition under different background-flow
intensity regimes? Spectral analysis, quadrant analysis and
three-dimensional spatial statistics are employed to characterize
this adjustment. Part II examines the dynamical mechanisms governing
these changes through scale-dependent turbulent kinetic energy,
velocity variance and momentum-flux covariance budgets.

\section{Methodology}
\label{sec:methodology}

\subsection{Numerical Model and Governing Equations}
\label{sec:numerical_model}

The numerical experiments are conducted using Cloud Model 1 
(CM1; \citealp{BryanFritsch2002}), a three-dimensional, nonhydrostatic 
atmospheric model configured for large-eddy simulation (LES). 
CM1 employs an Arakawa C-type staggered Cartesian grid and 
a three-stage Runge--Kutta time integration scheme. The 
energy-containing turbulent motions are explicitly resolved, 
while unresolved turbulent motions are parameterized using 
the prognostic subgrid-scale (SGS) turbulent kinetic energy 
closure of \citet{Deardorff1980}. No planetary boundary layer 
parameterization is employed.

The HURRCOAST configuration represents a localized region 
of the hurricane boundary layer undergoing a sea--land 
transition \citep{Rozoff2023,ChenRozoff2025}. Additional momentum tendencies represent the 
influence of the larger-scale cyclonic circulation within 
the Cartesian domain \citep{Bryan2017}. The compressible, nonhydrostatic governing equations for 
mass and momentum conservation are expressed in tensor 
notation as
\begin{equation}
    \frac{\partial \rho}{\partial t}
    +\frac{\partial(\rho u_j)}{\partial x_j}=0,
    \label{eq:continuity}
\end{equation}
\begin{equation}
    \frac{\mathrm{D}u_i}{\mathrm{D}t}
    =-c_p\theta_\rho\frac{\partial\pi'}{\partial x_i}
    +\delta_{i3}B+\epsilon_{ij3}fu_j
    -\frac{1}{\rho}\frac{\partial(\rho\tau_{ij})}{\partial x_j}
    +\mathcal{M}_i,
    \label{eq:momentum}
\end{equation}
where $u_i$ is the resolved velocity, $\rho$ is air density, 
$c_p$ is the specific heat capacity of dry air at constant 
pressure, $\theta_\rho$ is density potential temperature, 
$\pi'$ is perturbation Exner pressure, $B$ is buoyancy, 
$f$ is the Coriolis parameter, $\tau_{ij}$ is the SGS stress 
tensor, and $\mathcal{M}_i$ is the imposed mesoscale momentum 
tendency. Here, $\delta_{ij}$ and $\epsilon_{ijk}$ denote 
the Kronecker delta and Levi-Civita symbol, respectively, 
and $\mathrm{D}/\mathrm{D}t=\partial/\partial t+
u_j\partial/\partial x_j$.

The thermodynamic and moisture conservation equations are 
expressed as
\begin{equation}
    \frac{\mathrm{D}\theta}{\mathrm{D}t}
    =-\frac{1}{\rho}
    \frac{\partial(\rho F_{\theta,j})}{\partial x_j}
    +S_\theta,
    \qquad
    \frac{\mathrm{D}q_v}{\mathrm{D}t}
    =-\frac{1}{\rho}
    \frac{\partial(\rho F_{q,j})}{\partial x_j}
    +S_q,
    \label{eq:scalars}
\end{equation}
where $\theta$ is potential temperature, $q_v$ is water 
vapour mixing ratio, $F_{\theta,j}$ and $F_{q,j}$ are SGS 
scalar fluxes, and $S_\theta$ and $S_q$ represent additional 
source terms, including the imposed thermodynamic relaxation 
described in \S\ref{sec:experimental_setup}.

The mesoscale momentum tendencies account for large-scale 
radial and tangential momentum advection, centrifugal 
acceleration and the radial pressure-gradient force 
associated with gradient wind balance. These tendencies 
are determined by the prescribed gradient wind velocity 
$V_g$, radial distance from the vortex centre $R$, and 
radial gradient wind exponent $\alpha_g$, and are projected 
onto the Cartesian coordinate system following \citet{Bryan2017}.

The SGS stress tensor is parameterized using the 
eddy-viscosity closure of \citet{Deardorff1980}, with the 
eddy viscosity determined from the prognostic SGS 
turbulent kinetic energy, $e_{\mathrm{sgs}}$, and mixing 
length, $\ell$. The prognostic SGS energy closure accounts for production,
transport and dissipation.

\subsection{Experimental Setup}
\label{sec:experimental_setup}

A suite of 27 large-eddy simulations is conducted using a 
$3 \times 3 \times 3$ full-factorial experimental design, 
spanning three terrestrial surface roughness lengths, three 
sea surface temperatures (SSTs), and three background-flow 
intensity regimes nominally corresponding to hurricane 
Categories 1, 3 and 5. The parameter space is summarized in 
table~\ref{tab:experimental_parameters}. This experimental 
framework permits systematic investigation of the sensitivity 
of turbulent adjustment across the coastal transition to 
mechanical and thermodynamic surface forcing, as well as 
the intensity of the background flow.

\begin{table}
    \centering
    \begin{tabular}{lccc}
        \hline
        Parameter & Level 1 & Level 2 & Level 3 \\
        \hline
        Land surface roughness, $z_0$ ($\mathrm{m}$)
            & 0.1 & 0.4 & 1.0 \\
        Sea surface temperature ($^\circ\mathrm{C}$)
            & 26 & 28 & 30 \\
        Nominal hurricane intensity category
            & 1 & 3 & 5 \\
        Gradient wind, $V_g$ ($\mathrm{m\,s^{-1}}$)
            & 35 & 55 & 75 \\
        \hline
    \end{tabular}
    \caption{Experimental parameter space for the 27 
    large-eddy simulations. Each intensity regime comprises 
    nine simulations spanning all combinations of terrestrial 
    surface roughness and sea surface temperature.}
    \label{tab:experimental_parameters}
\end{table}

The computational domain spans $16\,\mathrm{km}$ in the 
cross-shore ($x$) direction, $4\,\mathrm{km}$ in the 
alongshore ($y$) direction and $2\,\mathrm{km}$ in the 
vertical ($z$) direction, comprising 
$800\times200\times100$ grid cells. All simulations employ 
a uniform isotropic grid spacing of 
$\Delta x=\Delta y=\Delta z=20\,\mathrm{m}$ and a numerical 
time step of $\Delta t=0.1\,\mathrm{s}$. Three-dimensional 
model fields are archived at intervals of $5\,\mathrm{s}$, 
providing high temporal resolution for investigating the 
evolution and spatial organization of energy-containing 
turbulent motions.

The coastline is situated at $x_c=8\,\mathrm{km}$, separating 
the upstream marine boundary layer from the downstream 
terrestrial boundary layer. The mean cross-shore flow is 
directed towards decreasing $x$, with the ocean occupying 
the eastern portion of the domain and land occupying the 
western portion. Open boundary conditions are imposed at 
the eastern and western boundaries, permitting cross-shore 
inflow and outflow, while periodic boundary conditions are 
imposed in the alongshore direction. An open upper boundary 
condition is employed, with a damping layer extending 
upwards from $z=1\,\mathrm{km}$ to mitigate the artificial 
reflection of vertically propagating disturbances.

The terrestrial surface temperature is held constant at 
$299.15\,\mathrm{K}$ ($26\,^\circ\mathrm{C}$) across all 
experiments. Surface momentum and thermodynamic exchange 
are parameterized using the MYNN surface-layer scheme. 
Over the ocean, the surface drag coefficient follows the 
wind-speed-dependent formulation of \citet{Donelan2004}, which accounts for the saturation of aerodynamic 
drag at high wind speeds. The terrestrial surface roughness 
length is spatially uniform within each experiment and 
varies systematically across the experimental ensemble.

The domain represents a localized region of the hurricane 
circulation at a prescribed radial distance of 
$R=20\,\mathrm{km}$ from the vortex centre. The radial 
distance, Coriolis parameter and radial gradient wind 
exponent are held constant across all simulations, 
isolating the influence of the prescribed gradient wind 
magnitude and surface boundary conditions. The fixed 
numerical and physical parameters are summarized in 
table~\ref{tab:fixed_parameters}.

\begin{table}
    \centering
    \begin{tabular}{lc}
        \hline
        Parameter & Value \\
        \hline
        Domain dimensions, $L_x\times L_y\times L_z$
            & $16\times4\times2\,\mathrm{km}^3$ \\
        Grid dimensions, $N_x\times N_y\times N_z$
            & $800\times200\times100$ \\
        Grid spacing, $\Delta x=\Delta y=\Delta z$
            & $20\,\mathrm{m}$ \\
        Numerical time step, $\Delta t$
            & $0.1\,\mathrm{s}$ \\
        Output interval, $\Delta t_{\mathrm{out}}$
            & $5\,\mathrm{s}$ \\
        Coastline location, $x_c$
            & $8\,\mathrm{km}$ \\
        Radial distance, $R$
            & $20\,\mathrm{km}$ \\
        Coriolis parameter, $f$
            & $7.3\times10^{-5}\,\mathrm{s^{-1}}$ \\
        Radial gradient wind exponent, $\alpha_g$
            & $-0.70$ \\
        Land surface temperature
            & $299.15\,\mathrm{K}$ \\
        Ocean surface drag formulation
            & \citet{Donelan2004} \\
        Cross-shore boundary conditions
            & Open \\
        Alongshore boundary conditions
            & Periodic \\
        Upper boundary condition
            & Open \\
        Damping layer base
            & $1\,\mathrm{km}$ \\
        Thermodynamic relaxation time, $\tau_{\mathrm{r}}$
            & $1800\,\mathrm{s}$ \\
        Total integration time
            & $2700\,\mathrm{s}$ \\
        Analysis period
            & $2400$--$2700\,\mathrm{s}$ \\
        \hline
    \end{tabular}
    \caption{Fixed numerical and physical parameters 
    common to all 27 large-eddy simulations.}
    \label{tab:fixed_parameters}
\end{table}

To maintain a representative upstream thermodynamic 
environment, the horizontally averaged atmospheric 
thermodynamic state over the ocean is relaxed towards 
the V45 reference profile of \citet{Chen2021}, 
with a relaxation timescale of 
$\tau_{\mathrm{r}}=1800\,\mathrm{s}$. The relaxation is 
restricted to the marine portion of the computational 
domain, allowing the thermodynamic structure of the 
terrestrial boundary layer to evolve in response to the 
modified surface boundary conditions and associated 
turbulent transport. The imposed thermodynamic relaxation 
tendencies are given by
\begin{equation}
    S_{\phi,\mathrm{r}}=
    \begin{cases}
        \displaystyle
        -\frac{\langle\phi\rangle_o(z,t)
        -\phi_{\mathrm{V45}}(z)}{\tau_{\mathrm{r}}},
        & x>x_c, \\[8pt]
        0, & x\leq x_c,
    \end{cases}
    \qquad \phi\in\{\theta,q_v\},
    \label{eq:thermodynamic_relaxation}
\end{equation}
where $\langle\phi\rangle_o$ denotes the horizontally 
averaged thermodynamic state over the marine portion 
of the domain and $\phi_{\mathrm{V45}}$ is the corresponding 
reference thermodynamic profile. Relaxation of the 
horizontally averaged profiles maintains the prescribed 
large-scale thermodynamic environment without directly 
damping individual turbulent fluctuations through the 
relaxation tendency.

\citet{ChenRozoff2025} demonstrated that comparable hurricane 
boundary layer simulations approach statistically steady 
conditions in domain-averaged surface winds and turbulent 
quantities after approximately 30 minutes of integration. 
Guided by this equilibration timescale, each simulation is 
integrated for a total of 45 minutes, with the initial 
40 minutes excluded from the analysis to allow for turbulence 
spin-up and adjustment of the boundary layer to the imposed 
surface conditions. The final 5 minutes 
($2400\leq t\leq2700\,\mathrm{s}$) constitute the analysis 
period. This integration strategy provides an additional 
10 minutes beyond the approximate equilibration timescale 
reported by \citet{ChenRozoff2025} before turbulence 
statistics are evaluated.

\begin{figure}
    \centering
    \includegraphics[width=\textwidth]{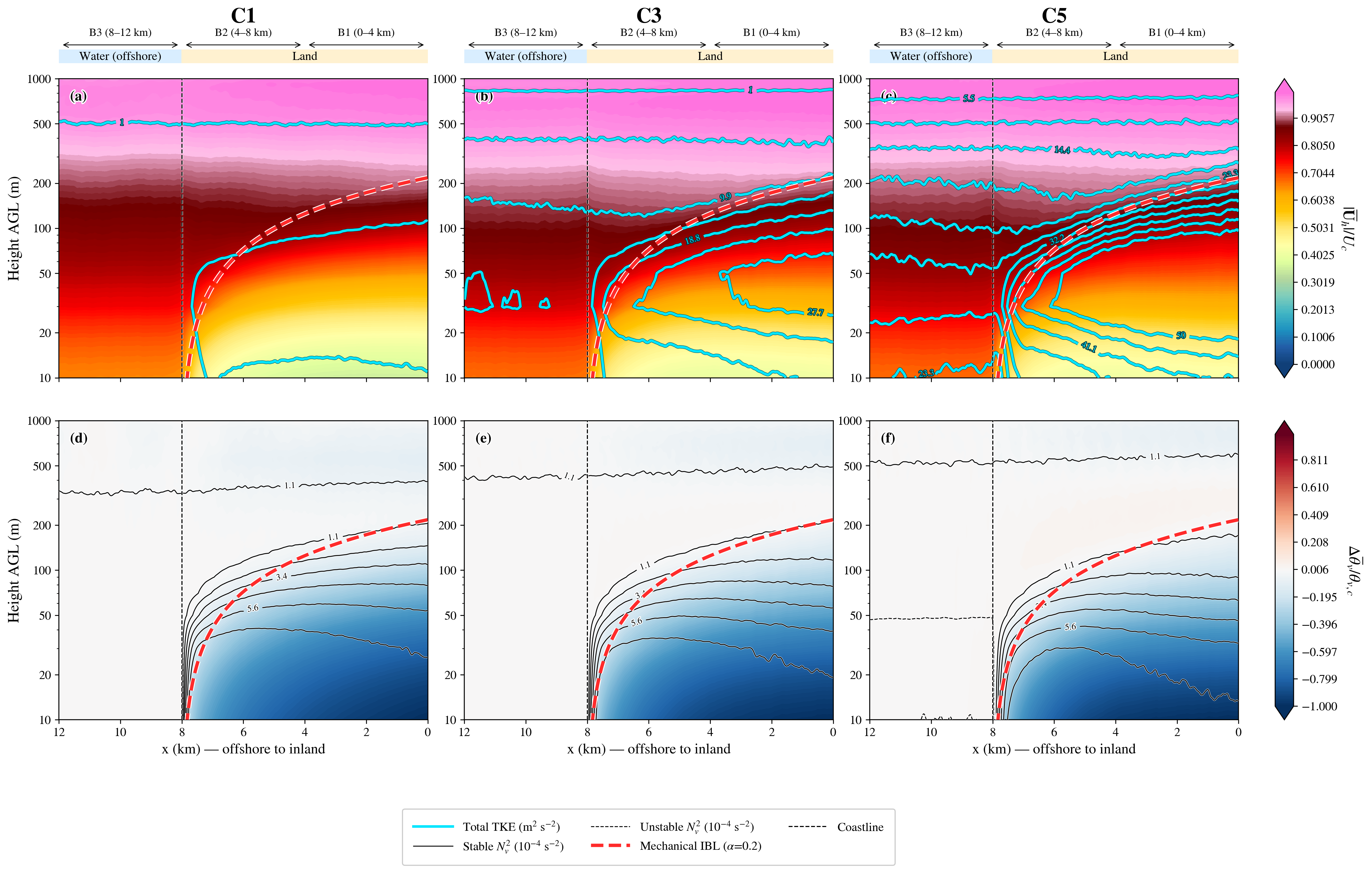}
    \caption{Alongshore-averaged cross-sectional structure 
    of the boundary layer across the sea--land transition 
    for Categories 1, 3 and 5 (columns from left to right). 
    Each intensity regime represents an ensemble average 
    across all nine combinations of terrestrial surface 
    roughness and sea surface temperature. Panels (a--c) 
    show the normalized horizontal wind speed 
    $\overline{|\mathbf{U}_h|}/U_c$ (shading), where $U_c$ 
    is the characteristic maximum wind speed for each 
    intensity regime, and total turbulent kinetic energy 
    (cyan contours). Panels (d--f) show the normalized 
    cross-shore variation in virtual potential temperature, 
    $\Delta\overline{\theta_v}/\theta_{v,c}$ (shading), 
    where $\theta_{v,c}$ is the characteristic mean virtual 
    potential temperature at each height, and the squared 
    Brunt--V\"ais\"al\"a frequency, $N_v^2$ (black contours). 
    Solid and dashed black contours denote statically stable 
    and unstable conditions, respectively. The red dashed 
    curve represents the theoretical mechanical internal 
    boundary layer height following \citet{Peterson1969}, given by 
    $h_{\mathrm{IBL}}=\alpha_{\mathrm{IBL}}z_0(X/z_0)^{0.8}$, 
    evaluated using a representative terrestrial surface 
    roughness length of $z_0=0.5\,\mathrm{m}$, downstream 
    distance $X=x_c-x$, and empirical stability-dependent 
    coefficient $\alpha_{\mathrm{IBL}}=0.2$. The vertical 
    black dashed line denotes the coastline at 
    $x_c=8\,\mathrm{km}$. The three analysis bands, B1, B2 
    and B3, are indicated above the upper panels. Height 
    is displayed on a logarithmic scale.}
    \label{fig:mean_boundary_layer}
\end{figure}

The alongshore ($y$-direction) averaged boundary layer 
structure is shown in figure~\ref{fig:mean_boundary_layer}, 
with ensemble averages computed across all nine combinations 
of surface roughness and sea surface temperature for each 
hurricane intensity category.

To characterize the spatial evolution of turbulence across 
the coastal transition, the analysis region is divided 
into three alongshore-oriented bands, each spanning 
$4\,\mathrm{km}$ in the cross-shore direction, as indicated 
in figure~\ref{fig:mean_boundary_layer}. Band 1 (B1; 
$0\leq x<4\,\mathrm{km}$) represents the far-inland region, 
where turbulence has undergone considerable adjustment 
to the terrestrial surface conditions. Band 2 (B2; 
$4\leq x<8\,\mathrm{km}$) encompasses the near-coastal 
terrestrial region immediately downstream of the roughness 
transition, where the internal boundary layer undergoes 
rapid development. Band 3 (B3; 
$8\leq x\leq12\,\mathrm{km}$) represents the upstream 
marine boundary layer and serves as a reference for 
characterizing turbulence prior to its interaction with 
the terrestrial surface. This spatial partitioning permits 
systematic comparison of the characteristic scales, spatial 
organization, geometrical anisotropy and momentum-transporting properties 
of energy-containing turbulence at different stages of 
adjustment to the coastal transition.

\subsection{Scale-Dependent Turbulence Diagnostics}
\label{sec:turbulence_diagnostics}

Turbulent perturbations are defined relative to the instantaneous 
alongshore mean to preserve cross-shore flow heterogeneity,
\begin{equation}
    \phi'=\phi-\overline{\phi},
    \qquad
    \overline{\phi}(x,z,t)=
    \frac{1}{L_y}\int_0^{L_y}\phi(x,y,z,t)\,\mathrm{d}y,
    \label{eq:reynolds_decomposition}
\end{equation}
where $L_y$ is the alongshore domain extent. One-dimensional 
spectral analysis is performed using the Fourier transform
\begin{equation}
    \widehat{\phi}(k_y;x,z,t)=
    \frac{1}{L_y}\int_0^{L_y}
    \phi'e^{-\mathrm{i}k_yy}\,\mathrm{d}y,
    \label{eq:fourier_transform}
\end{equation}
from which the premultiplied energy spectra and momentum 
cospectra are obtained,
\begin{equation}
    k_yE_{uu}=
    \frac{2k_y}{\Delta k_y}|\widehat{u}|^2,
    \qquad
    k_yC_{uw}=
    \frac{2k_y}{\Delta k_y}
    \operatorname{Re}
    \left(\widehat{u}\widehat{w}^{*}\right),
    \label{eq:spectra_cospectra}
\end{equation}
where $k_y$ is the alongshore angular wavenumber, 
$\Delta k_y$ is the spectral spacing, and $*$ denotes 
complex conjugation. Spectra and cospectra are averaged 
within each analysis band, over time and across experiments 
within each intensity regime. The dominant energy-containing 
and momentum-transporting wavenumbers are defined as
\begin{equation}
    k_{p,E}(z)=
    \underset{k_y}{\operatorname{arg\,max}}
    \left[k_yE_{uu}(k_y,z)\right],
    \qquad
    k_{p,M}(z)=
    \underset{k_y}{\operatorname{arg\,max}}
    \left|k_yC_{uw}(k_y,z)\right|,
    \label{eq:characteristic_wavenumbers}
\end{equation}
with wavelength $\lambda=2\upi/k$. Energy-weighted 
characteristic wavelengths are calculated as
\begin{equation}
    \lambda_{c,i,u}(z)=
    \frac{
        \displaystyle\int_{\mathcal{K}_i}
        \frac{2\upi}{k_i}E_{uu}^{(i)}(k_i,z)\,\mathrm{d}k_i
    }{
        \displaystyle\int_{\mathcal{K}_i}
        E_{uu}^{(i)}(k_i,z)\,\mathrm{d}k_i
    },
    \qquad i\in\{x,y\},
    \label{eq:characteristic_wavelength}
\end{equation}
where $\mathcal{K}_i$ is the retained wavenumber range. 
Horizontal geometrical anisotropy is characterized by 
the aspect ratio $\lambda_{c,x,u}/\lambda_{c,y,u}$.

Energy-containing motions are isolated using a log-Gaussian 
Fourier bandpass filter centred on $k_{p,E}$, with a half-power 
bandwidth of one-half octave and truncation at the onset 
of the inertial range. Quadrant analysis of the filtered 
and unfiltered perturbations characterizes the contributions 
of these motions to vertical momentum transport.

Three-dimensional conditional composites of significant 
quadrant events ($H_f>2$) are constructed about event centres 
at $90\,\mathrm{m}$ above ground level. The conditional excess 
momentum flux relative to the background flux is normalized as
\begin{equation}
    M_q^*(\Delta\boldsymbol{x})=
    \frac{\Delta M_q(\Delta\boldsymbol{x})}{\Delta M_0},
    \label{eq:normalized_excess_flux}
\end{equation}
where $\Delta M_0$ is the characteristic excess flux used 
for normalization. Isosurfaces of $M_q^*$ and conditional 
perturbation streamlines characterize the geometry and flow 
organization of momentum-transporting motions.

The spatial coherence of energy-containing turbulence is 
characterized through the three-dimensional autocorrelation 
of filtered cross-shore velocity perturbations,
\begin{equation}
    R_{uu}(\Delta\boldsymbol{x};z_r)=
    \frac{
        \left\langle
        u_f'(\boldsymbol{x}_r)
        u_f'(\boldsymbol{x}_r+\Delta\boldsymbol{x})
        \right\rangle
    }{
        \sqrt{
        \left\langle u_f'^2(\boldsymbol{x}_r)\right\rangle
        \left\langle
        u_f'^2(\boldsymbol{x}_r+\Delta\boldsymbol{x})
        \right\rangle
        }
    },
    \label{eq:spatial_autocorrelation}
\end{equation}
where $f$ denotes spectral filtering, $\boldsymbol{x}_r$ 
is the reference position at $z_r=90\,\mathrm{m}$, and 
angle brackets denote spatial, temporal and ensemble 
averaging within each analysis band and intensity regime.

\section{Results}
\label{sec:results}

\subsection{Spectral Characteristics of Energy-Containing Turbulence}
\label{sec:spectral_characteristics}

\begin{figure}
    \centering
    \includegraphics[width=\textwidth]{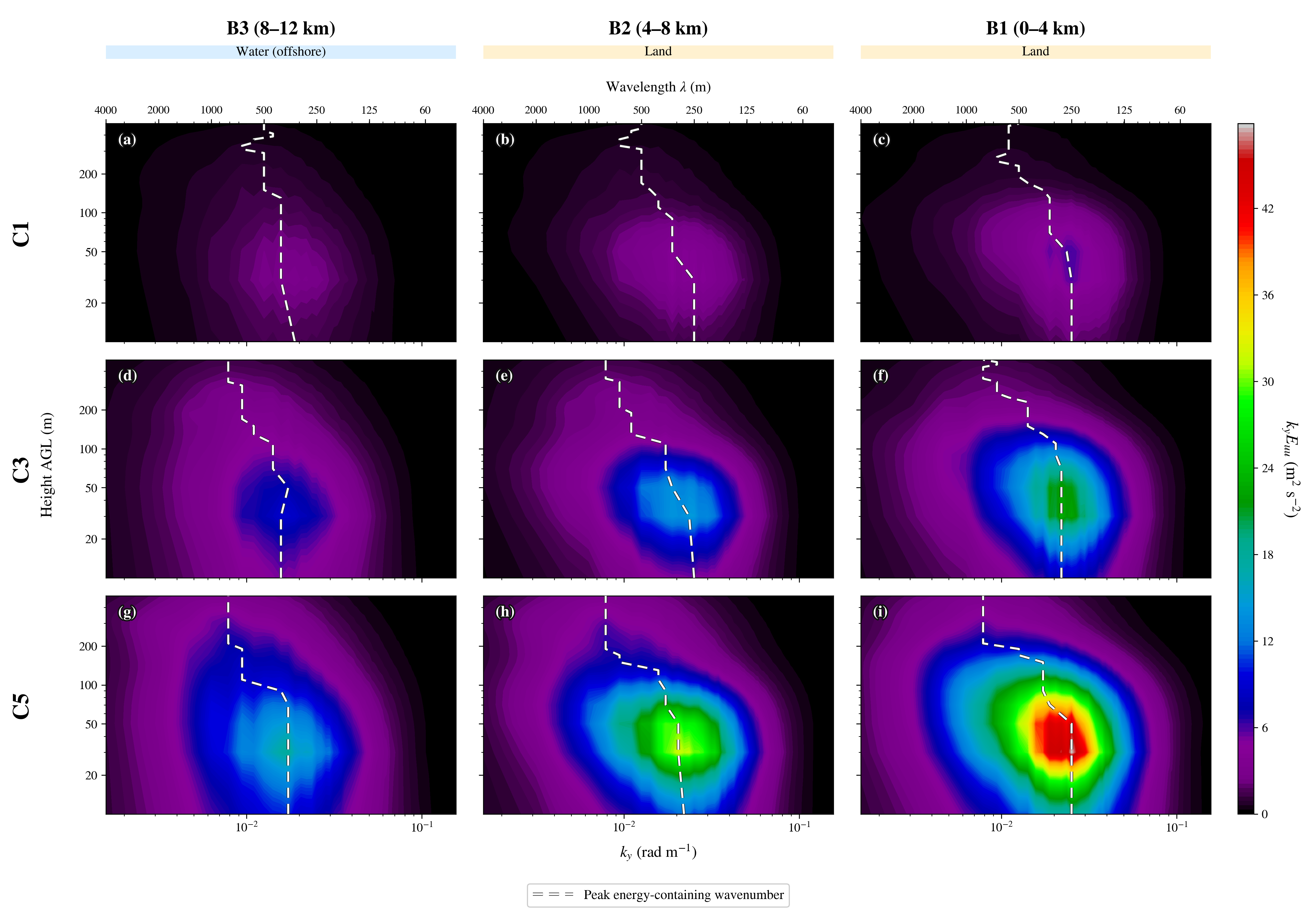}
    \caption{Premultiplied alongshore cross-shore velocity
    energy spectra, $k_yE_{uu}$, for the three intensity
    regimes (rows) and analysis bands (columns). Dashed white
    lines denote the dominant energy-containing wavenumber
    at each height. Corresponding wavelengths are indicated
    along the upper horizontal axis.}
    \label{fig:energy_spectra}
\end{figure}

The coastal transition produces a substantial amplification of
cross-shore velocity variance within the energy-containing range
(figure~\ref{fig:energy_spectra}). This amplification increases
with background-flow intensity, with the largest spectral
energy concentrations occurring in B1 for C5. Across all
intensity regimes, the dominant energy-containing wavelengths
decrease towards the surface and generally shift towards smaller
scales following the coastal transition. These modifications
are most pronounced below approximately $100\,\mathrm{m}$,
consistent with the development of the internal boundary layer
shown in figure~\ref{fig:mean_boundary_layer}. Above this
region, the spectral distributions exhibit weaker sensitivity
to the underlying surface transition.

\begin{figure}
    \centering
    \includegraphics[width=\textwidth]{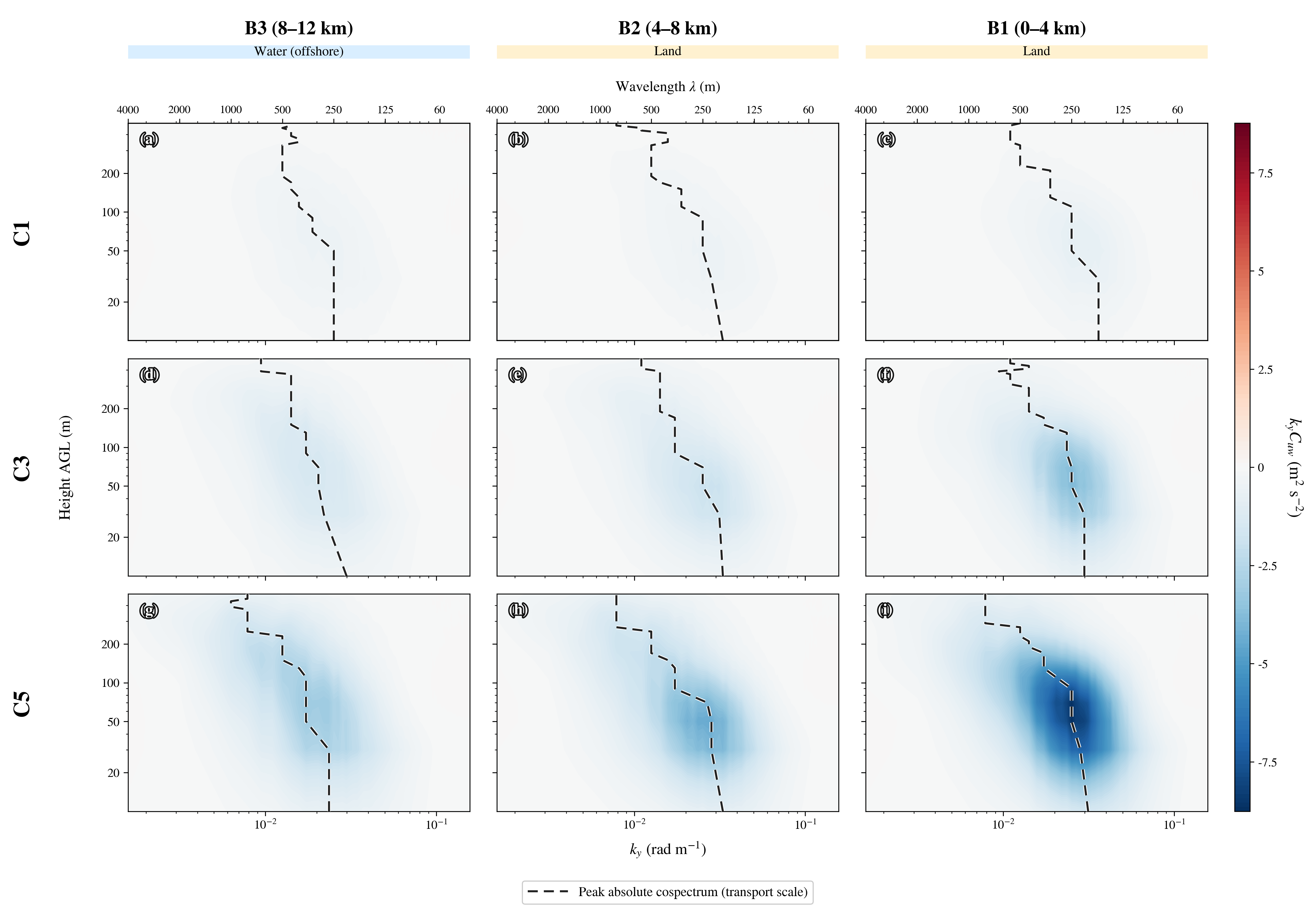}
    \caption{Premultiplied alongshore momentum-flux cospectra,
    $k_yC_{uw}$, for the three intensity regimes and analysis
    bands. Dashed black lines denote the wavenumber maximizing
    the absolute premultiplied cospectrum at each height.
    Negative values denote negative contributions to the
    resolved momentum covariance.}
    \label{fig:momentum_cospectra}
\end{figure}

The premultiplied momentum cospectra
(figure~\ref{fig:momentum_cospectra}) exhibit a corresponding
amplification of vertical momentum transport over land.
The dominant momentum-transporting wavelengths broadly
coincide with the energy-containing wavelengths, particularly
within the lowest $100\,\mathrm{m}$. The correspondence
between their spectral distributions indicates that the
energetically dominant motions also participate substantially
in vertical momentum exchange. Although the magnitude of
momentum transport increases considerably from C1 to C5,
the characteristic transport wavelengths exhibit comparatively
weak dependence on background-flow intensity.

\subsection{Spatial Organization and Geometrical Anisotropy}
\label{sec:spatial_organization}

\begin{figure}
    \centering
    \includegraphics[width=\textwidth]{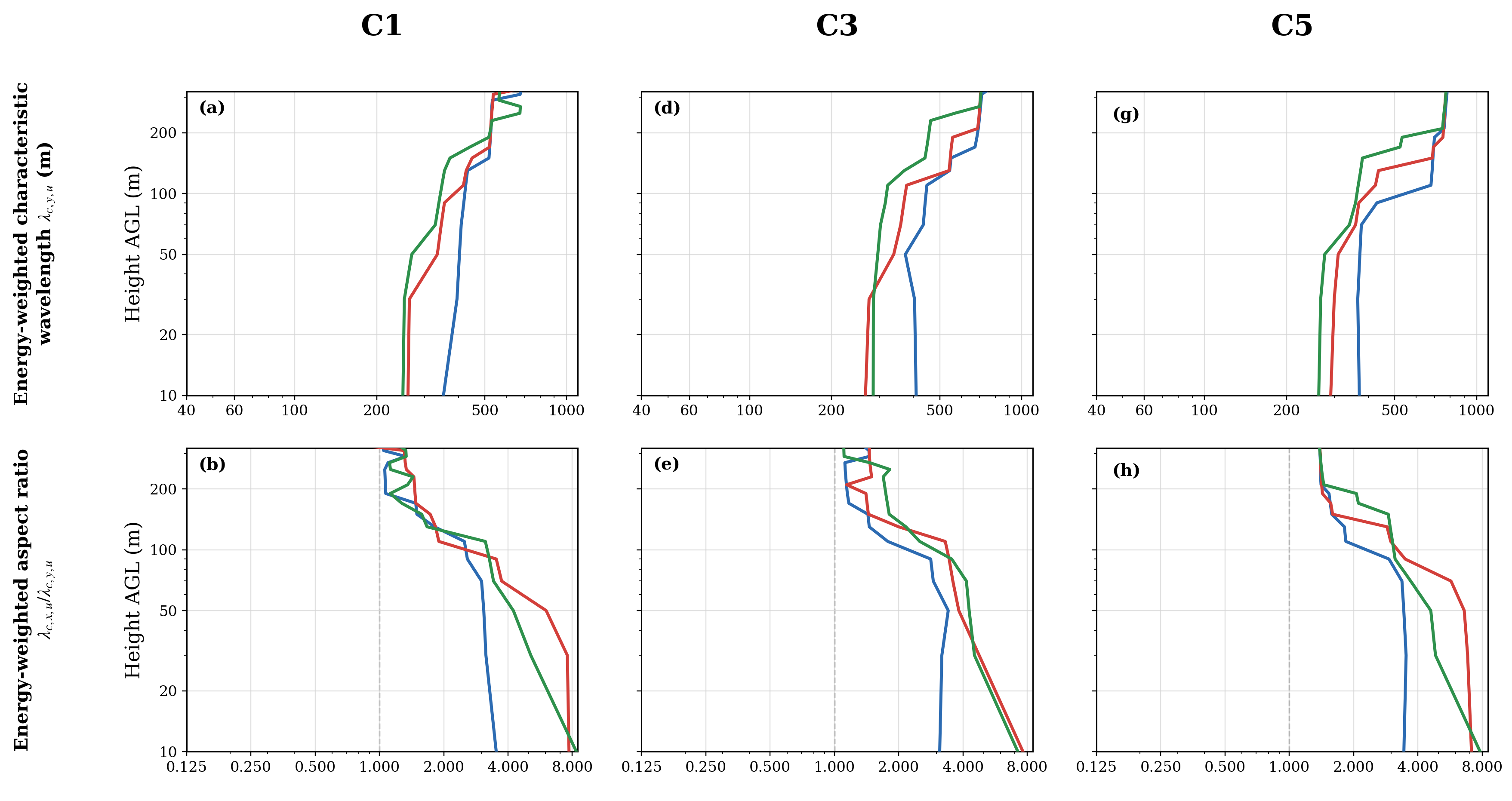}
    \caption{Vertical profiles of the energy-weighted
    characteristic alongshore wavelength,
    $\lambda_{c,y,u}$ (upper row), and horizontal
    aspect ratio, $\lambda_{c,x,u}/\lambda_{c,y,u}$
    (lower row), for the three intensity regimes.
    Blue, red and green curves represent B3, B2 and B1,
    respectively. The vertical dashed line denotes
    equal characteristic horizontal dimensions.}
    \label{fig:characteristic_scales}
\end{figure}

The energy-weighted characteristic wavelengths
(figure~\ref{fig:characteristic_scales}) demonstrate a
systematic reduction in the alongshore dimensions of
energy-containing turbulence following the coastal
transition. Below approximately $50\,\mathrm{m}$,
characteristic alongshore wavelengths decrease from
approximately $350$--$450\,\mathrm{m}$ offshore to
$250$--$350\,\mathrm{m}$ over land. Concurrently, the
horizontal aspect ratio increases from approximately
$3$--$4$ offshore to $7$--$8$ near the terrestrial
surface, indicating enhanced preferential elongation
in the cross-shore direction. The aspect ratios approach
unity with increasing height, indicating a progressive
reduction in horizontal geometrical anisotropy away
from the surface. These trends are broadly consistent
across all three intensity regimes.

\begin{figure}
    \centering
    \includegraphics[width=\textwidth]{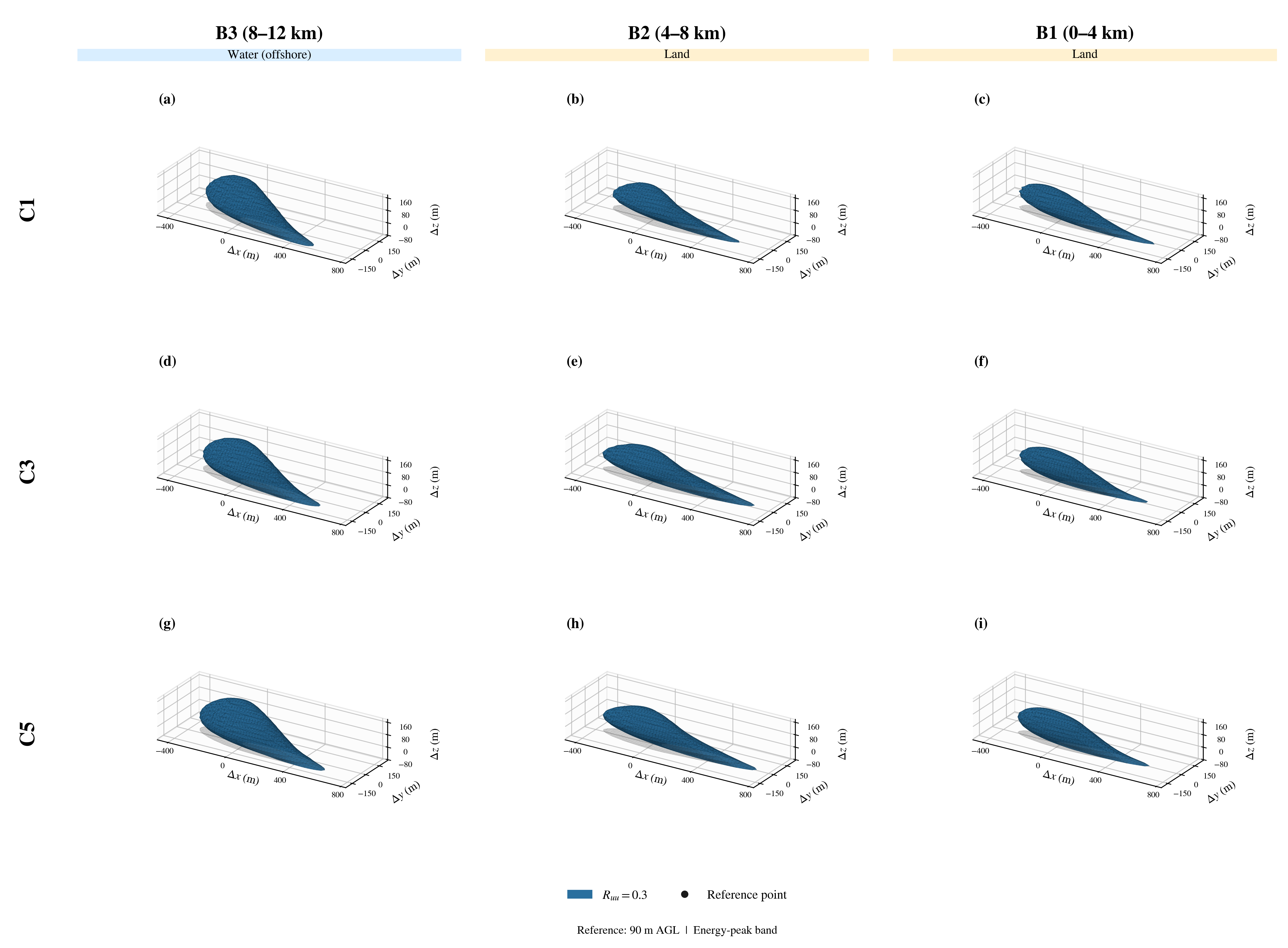}
    \caption{Three-dimensional autocorrelation isosurfaces
    of energy-containing cross-shore velocity perturbations,
    evaluated at $R_{uu}=0.30$ about a reference height of
    $90\,\mathrm{m}$ above ground level. Rows and columns
    correspond to intensity regimes and analysis bands,
    respectively. Black markers denote the reference
    positions.}
    \label{fig:spatial_autocorrelation}
\end{figure}

The three-dimensional autocorrelation isosurfaces
(figure~\ref{fig:spatial_autocorrelation}) further
illustrate this geometrical reorganization. Offshore
structures exhibit comparatively greater vertical extent
and inclination, whereas terrestrial structures become
more elongated and vertically confined. This transition
is evident across all three intensity regimes, suggesting
that the geometrical response to the surface transition
is comparatively robust despite substantial differences
in turbulent energy. The enhanced horizontal elongation
is consistent with the increased spectral aspect ratios,
providing independent statistical evidence of the
reorganization of energy-containing turbulence over land.

\subsection{Momentum Transport and Conditional Organization}
\label{sec:momentum_transport}

\begin{figure}
    \centering
    \includegraphics[width=\textwidth]{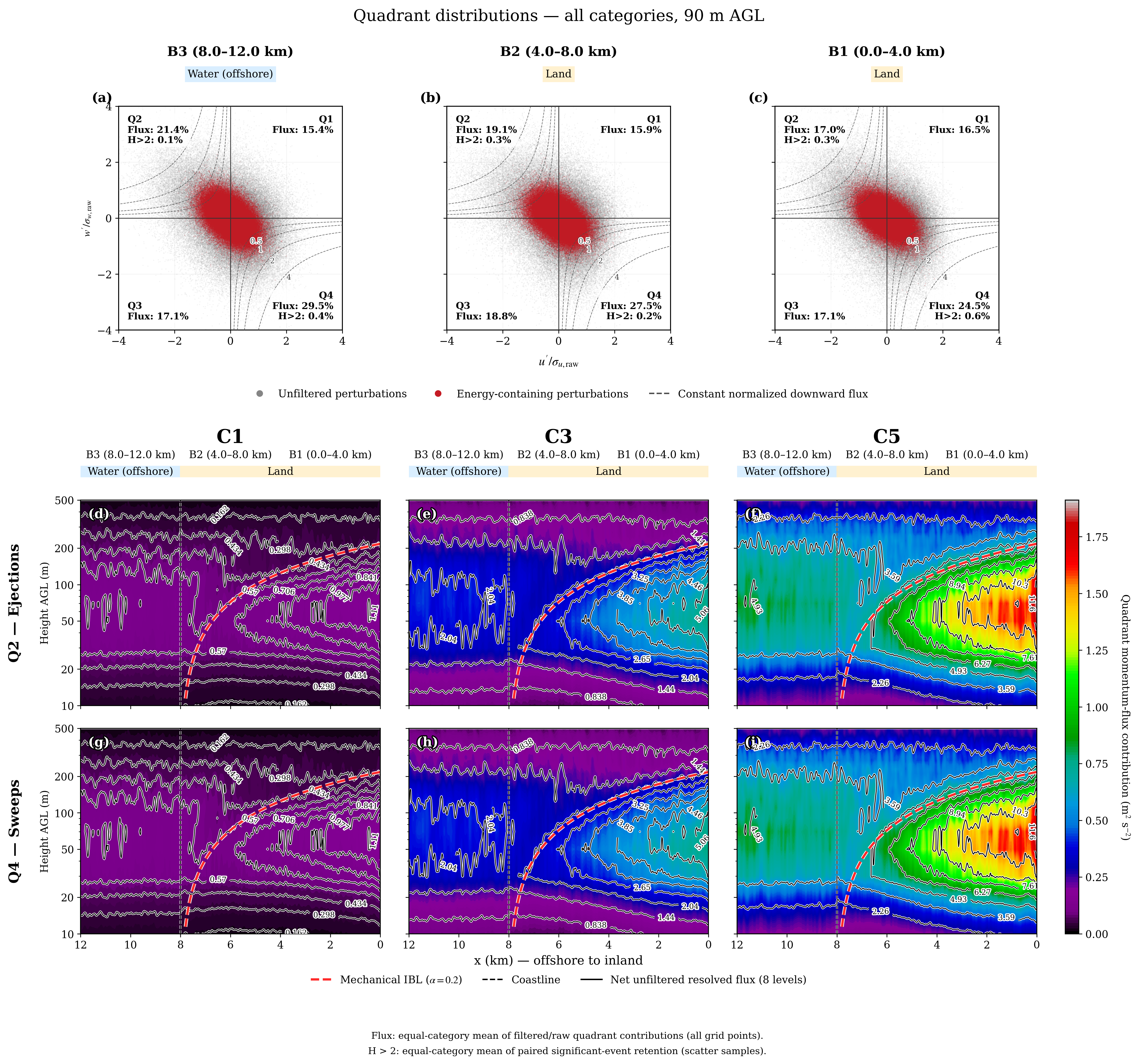}
    \caption{Quadrant analysis of unfiltered and
    energy-containing velocity perturbations. Panels
    (a--c) show normalized quadrant distributions at
    $90\,\mathrm{m}$ above ground level, with grey and
    red markers denoting unfiltered and filtered
    perturbations, respectively. Dashed hyperbolae
    indicate constant normalized momentum flux,
    $H=|u'w'|/(\sigma_{u,\mathrm{raw}}
    \sigma_{w,\mathrm{raw}})$. Reported percentages
    denote filtered-to-unfiltered quadrant flux ratios
    and paired significant-event retention for $H>2$.
    Panels (d--i) show the dimensional momentum-flux
    contributions of filtered ejections and sweeps.
    Contours denote net unfiltered resolved momentum
    flux, and red dashed curves denote the theoretical
    mechanical internal boundary layer height.}
    \label{fig:quadrant_analysis}
\end{figure}

Quadrant analysis reveals that energy-containing motions
contribute substantially to cumulative momentum transport
despite retaining relatively few extreme transport events
(figure~\ref{fig:quadrant_analysis}). Across B3, B2 and B1,
the filtered motions retain $21.4$, $19.1$ and $17.0\%$
of the unfiltered ejection contributions, respectively,
and $29.5$, $27.5$ and $24.5\%$ of the corresponding
sweep contributions. However, fewer than $1\%$ of paired
significant events satisfying the quadrant hole criterion
are retained within the filtered fields. Consequently,
the cumulative momentum transport associated with the
energy-containing range arises predominantly from the
collective contributions of less extreme motions.

The dimensional momentum-flux contributions of both
ejections and sweeps increase substantially within the
developing terrestrial internal boundary layer, particularly
for C3 and C5. The simultaneous decrease in their fractional
contributions indicates that momentum transport outside
the selected energy-containing range is amplified more
strongly in relative terms during coastal adjustment.

\begin{figure}
    \centering
    \includegraphics[width=\textwidth]{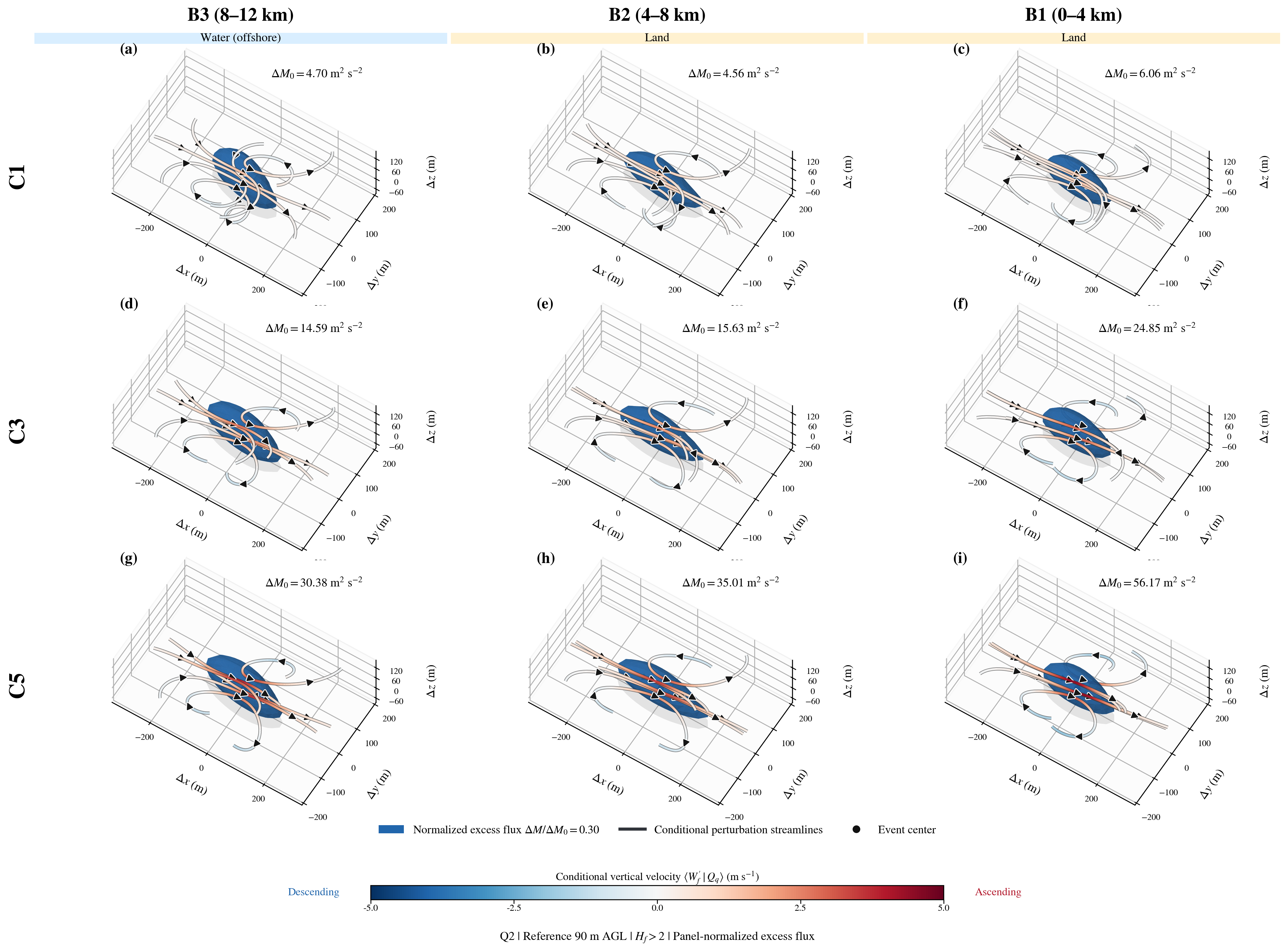}
    \caption{Three-dimensional conditional composites of
    significant energy-containing ejections (Q2) identified
    at $90\,\mathrm{m}$ above ground level using $H_f>2$.
    Blue isosurfaces denote normalized excess momentum flux
    $\Delta M/\Delta M_0=0.30$. Streamlines represent the
    conditionally averaged perturbation velocity field and
    are coloured by conditional vertical velocity.
    Black markers denote event centres, and $\Delta M_0$
    is reported separately for each composite.}
    \label{fig:conditional_ejections}
\end{figure}

\begin{figure}
    \centering
    \includegraphics[width=\textwidth]{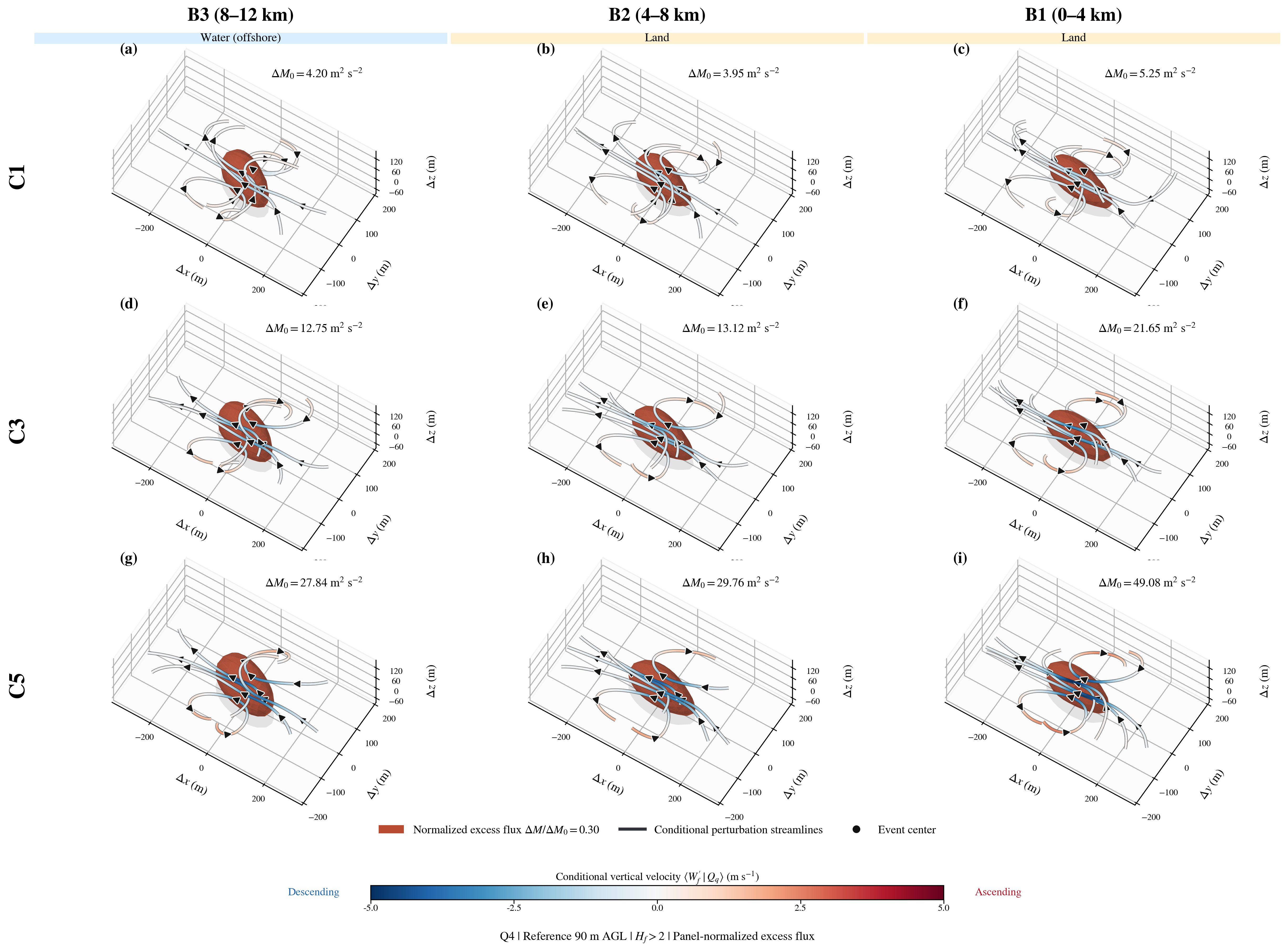}
    \caption{As in figure~\ref{fig:conditional_ejections},
    but for significant energy-containing sweeps (Q4).
    Red isosurfaces denote normalized excess momentum flux
    $\Delta M/\Delta M_0=0.30$.}
    \label{fig:conditional_sweeps}
\end{figure}

Conditional composites of significant ejections and sweeps
(figures~\ref{fig:conditional_ejections}
and~\ref{fig:conditional_sweeps}) reveal organized ascending
and descending motions surrounded by rotational perturbation
flow. Both event types exhibit greater horizontal elongation
over land, consistent with the spatial statistics presented
in figure~\ref{fig:spatial_autocorrelation}. Despite this
geometrical modification, their fundamental conditional
flow organization remains broadly recognizable across
the coastal transition.

The characteristic excess momentum flux increases
substantially with background-flow intensity and downstream
distance. Between B3 and B1, the characteristic excess flux
of C5 ejections increases from $30.38$ to
$56.17\,\mathrm{m^2\,s^{-2}}$, while that of C5 sweeps
increases from $27.84$ to $49.08\,\mathrm{m^2\,s^{-2}}$.
These correspond to increases of approximately $85\%$
and $76\%$, respectively. The conditional structures
therefore demonstrate that coastal adjustment modifies
both the geometry and intensity of organized
momentum-transporting motions.

\section{Discussion}
\label{sec:discussion}

\subsection{Influence of Internal Boundary Layer Development on
Energy-Containing Turbulent Scales and Spatial Organization}

As the internal boundary layer develops downstream from B3 to B1,
figures~\ref{fig:characteristic_scales} and~\ref{fig:spatial_autocorrelation} demonstrate an increase in the geometrical
anisotropy of energy-containing turbulence, characterized by
preferential elongation in the cross-shore direction. This
reorganization may result from the increasing dominance of
cross-shore vertical shear in turbulent production, preferentially
amplifying cross-shore velocity perturbations. Furthermore,
figure~\ref{fig:energy_spectra} reveals a reduction of several hundred metres in the
characteristic spanwise energy-containing wavelengths within the
near-surface layer. This finding contrasts with the findings of \citet{Lee2015},
who identified wider spanwise turbulent structures following
the transition. These structures resemble hairpin vortices,
although it remains unclear whether such motions dominate the
energy-containing range examined in the present study. The
apparent discrepancy may therefore arise from differences in
the turbulent scales being characterized.

\subsection{Amplification of Vertical Momentum Transport
by Energy-Containing Turbulence}

Figures~\ref{fig:quadrant_analysis}, \ref{fig:conditional_ejections} and~\ref{fig:conditional_sweeps} demonstrate a substantial intensification of
vertical momentum transport by energy-containing turbulence
following the sea--land transition. This amplification is
likely associated with enhanced mechanical production arising
from increased near-surface vertical shear within the developing
internal boundary layer. \citet{Zhang2024} demonstrated
that surface roughness substantially modifies the exchange of
kinetic energy between mean and turbulent motions, while \citet{Ma2025} identified roughness-induced modifications
to large-scale turbulent organization and nonlinear interscale
energy exchange. Together, these findings suggest that the
coastal transition may alter both the production and spectral
distribution of momentum-transporting turbulence. Although
the absolute momentum transport associated with energy-containing
motions increases inland, their fractional contribution decreases
slightly, suggesting a comparatively stronger amplification of
transport outside the selected energy-containing range. The
relative importance of shear production, pressure redistribution
and nonlinear interscale interactions in governing these changes
is investigated in Part II.

\section{Conclusions}
\label{sec:conclusions}

This study investigated the adjustment of energy-containing
boundary-layer turbulence across the sea--land transition
using 27 large-eddy simulations spanning three background-flow
intensity regimes, terrestrial surface roughness lengths and
sea surface temperatures. Spectral analysis, quadrant analysis
and three-dimensional spatial statistics were employed to
characterize the evolution of turbulent scales, geometrical
anisotropy and vertical momentum transport.

The development of the terrestrial internal boundary layer
is accompanied by a reduction in the characteristic spanwise
wavelengths of energy-containing turbulence and an increase
in preferential cross-shore elongation. Three-dimensional
spatial correlations further reveal a reduction in vertical
coherence, indicating that the coastal transition substantially
modifies the geometry of energy-containing motions. These
structural changes are consistent across all three intensity
regimes, despite considerable differences in turbulent energy.

Vertical momentum transport associated with energy-containing
turbulence intensifies following the coastal transition,
with the greatest dimensional contributions occurring under
the strongest background-flow conditions. Quadrant analysis
demonstrates that these motions contribute substantially to
cumulative momentum transport despite accounting for relatively
few extreme transport events. Conditional composites further
reveal that organized ejections and sweeps undergo both
geometrical reorganization and amplification as the boundary
layer adjusts to the terrestrial surface.

Collectively, these findings demonstrate that internal
boundary layer development fundamentally alters the
scale-dependent structure and momentum-transporting properties
of energy-containing turbulence. Enhanced mechanical production
associated with increased vertical shear is proposed as a
potential mechanism governing these adjustments. Part II
examines this hypothesis through spectral turbulent kinetic
energy, velocity variance and momentum-flux covariance budgets,
establishing the relative importance of the dynamical processes
underlying the characteristics identified in the present study.

\bibliographystyle{jfm}
\bibliography{references}

@article{BryanFritsch2002,
 author={Bryan, George H. and Fritsch, J. Michael},
 title={A Benchmark Simulation for Moist Nonhydrostatic Numerical Models},
 journal={Monthly Weather Review}, year={2002}, volume={130}, number={12}, pages={2917--2928},
 doi={10.1175/1520-0493(2002)130<2917:ABSFMN>2.0.CO;2}
}

@article{Deardorff1980,
 author={Deardorff, J. W.}, title={Stratocumulus-capped mixed layers derived from a three-dimensional model},
 journal={Boundary-Layer Meteorology}, year={1980}, volume={18}, pages={495--527}, doi={10.1007/BF00119502}
}

@article{Bryan2017,
 author={Bryan, George H. and Worsnop, Rochelle P. and Lundquist, Julie K. and Zhang, Jun A.},
 title={A Simple Method for Simulating Wind Profiles in the Boundary Layer of Tropical Cyclones},
 journal={Boundary-Layer Meteorology}, year={2017}, volume={162}, pages={475--502}, doi={10.1007/s10546-016-0207-0}
}

@article{Chen2021,
 author={Chen, Xiaomin and Bryan, George H. and Zhang, Jun A. and Cione, Joseph J. and Marks, Frank D.},
 title={A Framework for Simulating the Tropical Cyclone Boundary Layer Using Large-Eddy Simulation and Its Use in Evaluating {PBL} Parameterizations},
 journal={Journal of the Atmospheric Sciences}, year={2021}, volume={78}, number={11}, pages={3559--3574}, doi={10.1175/JAS-D-20-0227.1}
}

@article{ChenRozoff2025,
 author={Chen, Xiaomin and Rozoff, Christopher M.}, title={Large-Eddy Simulation of Internal Boundary Layers and Near-Surface Wind Estimation During Hurricane Landfalls},
 journal={Geophysical Research Letters}, year={2025}, volume={52}, number={11}, pages={e2025GL114816}, doi={10.1029/2025GL114816}
}

@article{Donelan2004,
 author={Donelan, M. A. and Haus, B. K. and Reul, N. and Plant, W. J. and Stiassnie, M. and Graber, H. C. and Brown, O. B. and Saltzman, E. S.},
 title={On the limiting aerodynamic roughness of the ocean in very strong winds}, journal={Geophysical Research Letters}, year={2004}, volume={31}, number={18}, pages={L18306}, doi={10.1029/2004GL019460}
}

@article{Peterson1969,
 author={Peterson, E. W.}, title={Modification of mean flow and turbulent energy by a change in surface roughness under conditions of neutral stability}, journal={Quarterly Journal of the Royal Meteorological Society}, year={1969}, volume={95}, pages={561--575}, doi={10.1002/qj.49709540509}
}

@article{Lee2015,
 author={Lee, Jae Hwa}, title={Turbulent boundary layer flow with a step change from smooth to rough surface}, journal={International Journal of Heat and Fluid Flow}, year={2015}, doi={10.1016/j.ijheatfluidflow.2015.05.001}
}

@article{Zhang2024,
 author={Zhang, Enwei and Wang, Zhan and Liu, Qingquan}, title={Turbulent momentum and kinetic energy transfer of channel flow over three-dimensional wavy walls}, journal={Physical Review Fluids}, year={2024}, volume={9}, pages={034602}, doi={10.1103/PhysRevFluids.9.034602}
}

@article{Ma2025,
 author={Ma, Guo-Zhen and Xu, Chun-Xiao and Sung, Hyung Jin and Tian, Hai-Ping and Huang, Wei-Xi}, title={Inter-scale energy transfer and interaction in a turbulent channel flow with randomly distributed wall roughness}, journal={Journal of Fluid Mechanics}, year={2025}, volume={1015}, pages={A2}, doi={10.1017/jfm.2025.10352}
}

@article{Rozoff2023,
 author={Rozoff, Christopher M. and Nolan, David S. and Bryan, George H. and Hendricks, Eric A. and Knievel, Jason C.}, title={Large-Eddy Simulations of the Tropical Cyclone Boundary Layer at Landfall in an Idealized Urban Environment}, journal={Journal of Applied Meteorology and Climatology}, year={2023}, volume={62}, number={11}, doi={10.1175/JAMC-D-23-0024.1}
}

@article{KaplanDeMaria1995,
 author={Kaplan, John and DeMaria, Mark}, title={A Simple Empirical Model for Predicting the Decay of Tropical Cyclone Winds after Landfall}, journal={Journal of Applied Meteorology}, year={1995}, volume={34}, number={11}, pages={2499--2512}, url={https://journals.ametsoc.org/view/journals/apme/34/11/1520-0450_1995_034_2499_asemfp_2_0_co_2.xml}
}

@book{Townsend1976,
 author={Townsend, A. A.}, title={The Structure of Turbulent Shear Flow}, publisher={Cambridge University Press}, edition={2}, year={1976}
}

@article{Foster2006,
 author={Foster, Ralph C. and Vianey, Francois and Drobinski, Philippe and Carlotti, Pierre}, title={Near-surface coherent structures and the vertical momentum flux in a large-eddy simulation of the neutrally-stratified boundary layer}, journal={Boundary-Layer Meteorology}, year={2006}, volume={120}, pages={229--255}, doi={10.1007/s10546-006-9054-8}
}

@article{Finnigan2009,
 author={Finnigan, John J. and Shaw, Roger H. and Patton, Edward G.}, title={Turbulence structure above a vegetation canopy}, journal={Journal of Fluid Mechanics}, year={2009}, volume={637}, pages={387--424}, doi={10.1017/S0022112009990589}
}

@article{GreeneSalesky2024,
 author={Greene, Brian R. and Salesky, S. T.}, title={Coherent structures in stably stratified wall-bounded turbulent flows}, journal={Journal of Fluid Mechanics}, year={2024}, volume={989}, pages={A19}, doi={10.1017/jfm.2024.494}
}

@article{Kepert2001,
 author={Kepert, Jeff}, title={The dynamics of boundary layer jets within the tropical cyclone core. Part I: Linear theory}, journal={Journal of the Atmospheric Sciences}, year={2001}, volume={58}, pages={2469--2484}, doi={10.1175/1520-0469(2001)058<2469:TDOBLJ>2.0.CO;2}
}

@article{KepertWang2001,
 author={Kepert, Jeff and Wang, Yuqing}, title={The dynamics of boundary layer jets within the tropical cyclone core. Part II: Nonlinear enhancement}, journal={Journal of the Atmospheric Sciences}, year={2001}, volume={58}, pages={2485--2501}, doi={10.1175/1520-0469(2001)058<2485:TDOBLJ>2.0.CO;2}
}

@article{Momen2021,
 author={Momen, Mostafa and Parlange, Marc B. and Giometto, Marco G.}, title={Scrambling and reorientation of classical atmospheric boundary layer turbulence in hurricane winds}, journal={Geophysical Research Letters}, year={2021}, volume={48}, pages={e2020GL091695}, doi={10.1029/2020GL091695}
}

@article{Galperin2025,
 author={Galperin, Boris and Nickerson, Alexander K. and King, Gregory P. and Zhang, Jun A.}, title={Turbulence of tropical cyclones: From peristrophic to zonostrophic}, journal={Journal of Geophysical Research: Atmospheres}, year={2025}, volume={130}, number={14}, pages={e2024JD042733}, doi={10.1029/2024JD042733}
}

@article{Oguejiofor2024,
 author={Oguejiofor, Chibueze N. and Bryan, George H. and Rotunno, Richard and Sullivan, Peter P. and Richter, David H.}, title={The role of turbulence in an intense tropical cyclone: Momentum diffusion, eddy viscosities, and mixing lengths}, journal={Journal of the Atmospheric Sciences}, year={2024}, volume={81}, number={8}, doi={10.1175/JAS-D-23-0209.1}
}

@article{Foster2005,
 author={Foster, Ralph C.}, title={Why rolls are prevalent in the hurricane boundary layer}, journal={Journal of the Atmospheric Sciences}, year={2005}, volume={62}, pages={2647--2661}, doi={10.1175/JAS3475.1}
}

@article{WangTang2024,
 author={Wang, Shanghong and Tang, Jie}, title={Analyzing coherent structures in the tropical cyclone boundary layer using large eddy simulations}, journal={Tropical Cyclone Research and Review}, year={2024}, volume={13}, pages={230--238}, doi={10.1016/j.tcrr.2024.09.002}
}

@misc{OguejioforRichter2025,
 author={Oguejiofor, Chibueze N. and Richter, David H.}, title={Near-surface coherent structures in an intense tropical cyclone: Conditional eddies and vertical momentum fluxes}, year={2025}, howpublished={arXiv preprint arXiv:2504.00293}, url={https://arxiv.org/abs/2504.00293}
}

@mastersthesis{Yunge2024,
 author={Yunge, Jimmy}, title={Observations and Simulations of Small-Scale, Wave-Like Coherent Structures Along the Inner Edge of the Tropical Cyclone Eyewall}, school={University of Miami}, year={2024}, month={May}
}

@article{FangChen2026,
 author={Fang, Juan and Chen, Xiaomin}, title={High-wavenumber eddies in the eyewall of simulated Hurricane Earl (2010): Structure, evolution, and impact on near-surface strong winds}, journal={Journal of the Atmospheric Sciences}, year={2026}, volume={83}, number={2}, pages={215--236}, doi={10.1175/JAS-D-24-0201.1}
}

@article{YungeNolan2026,
 author={Yunge, Jimmy and Nolan, David S.}, title={Ground-based Doppler radar observations of wave-like coherent structures along the inner edge of the tropical cyclone eyewall}, journal={Monthly Weather Review}, year={2026}, volume={154}, number={6}, pages={1243--1267}, doi={10.1175/MWR-D-25-0203.1}
}

@article{Hirth2012,
 author={Hirth, Brian D. and Schroeder, John L. and Weiss, Christopher C. and Smith, Douglas A. and Biggerstaff, Michael I.}, title={Research radar analyses of the internal boundary layer over Cape Canaveral, Florida, during the landfall of Hurricane Frances (2004)}, journal={Weather and Forecasting}, year={2012}, volume={27}, pages={1349--1372}, doi={10.1175/WAF-D-12-00014.1}
}

@article{Alford2020,
 author={Alford, A. Addison and Zhang, Jun A. and Biggerstaff, Michael I. and Dodge, Peter and Marks, Frank D. and Bodine, David J.}, title={Transition of the hurricane boundary layer during the landfall of Hurricane Irene (2011)}, journal={Journal of the Atmospheric Sciences}, year={2020}, volume={77}, pages={3509--3531}, doi={10.1175/JAS-D-19-0290.1}
}

@article{SabetSarvestaniMomen2026,
 author={Sabet Sarvestani, Fateme and Momen, Mostafa}, title={Hurricane boundary layer turbulence dynamics over complex urban canopies using large-eddy simulations}, journal={Journal of Geophysical Research: Atmospheres}, year={2026}, volume={131}, pages={e2025JD045860}, doi={10.1029/2025JD045860}
}

@article{Emanuel2005,
  author  = {Emanuel, Kerry},
  title   = {Increasing destructiveness of tropical cyclones
             over the past 30 years},
  journal = {Nature},
  year    = {2005},
  volume  = {436},
  pages   = {686--688},
  doi     = {10.1038/nature03906}
}

@article{Weinkle2018,
  author  = {Weinkle, Jessica and Landsea, Chris and
             Collins, Douglas and Musulin, Rade and
             Crompton, Ryan P. and Klotzbach, Philip J.
             and Pielke, Roger},
  title   = {Normalized hurricane damage in the continental
             United States 1900--2017},
  journal = {Nature Sustainability},
  year    = {2018},
  volume  = {1},
  pages   = {808--813},
  doi     = {10.1038/s41893-018-0165-2}
}

@article{Deryugina2018,
  author  = {Deryugina, Tatyana and Kawano, Laura and
             Levitt, Steven},
  title   = {The economic impact of Hurricane Katrina on
             its victims: Evidence from individual
             tax returns},
  journal = {American Economic Journal: Applied Economics},
  year    = {2018},
  volume  = {10},
  number  = {2},
  pages   = {202--233},
  doi     = {10.1257/app.20160307}
}

@article{YoungHsiang2024,
  author  = {Young, Rachel and Hsiang, Solomon},
  title   = {Mortality caused by tropical cyclones
             in the United States},
  journal = {Nature},
  year    = {2024},
  volume  = {635},
  pages   = {121--128},
  doi     = {10.1038/s41586-024-07945-5}
}

@article{MurnaneElsner2012,
  author  = {Murnane, Richard J. and Elsner, James B.},
  title   = {Maximum wind speeds and US hurricane losses},
  journal = {Geophysical Research Letters},
  year    = {2012},
  volume  = {39},
  doi     = {10.1029/2012GL052740}
}

@article{Done2018,
  author  = {Done, James M. and Simmons, Kevin M. and
             Czajkowski, Jeffrey},
  title   = {Relationship between residential losses and
             hurricane winds: Role of the Florida
             Building Code},
  journal = {ASCE-ASME Journal of Risk and Uncertainty
             in Engineering Systems, Part A:
             Civil Engineering},
  year    = {2018},
  volume  = {4},
  number  = {1},
  pages   = {04018001},
  doi     = {10.1061/AJRUA6.0000947}
}

@misc{NOAA2025,
  author = {{National Oceanic and Atmospheric Administration}},
  title  = {2024: An active year of U.S. billion-dollar
            weather and climate disasters},
  year   = {2025},
  url    = {https://www.climate.gov/news-features/blogs/beyond-data/2024-active-year-us-billion-dollar-weather-and-climate-disasters}
}

\end{document}